\documentclass[letterpaper,journal]{IEEEtran}
\usepackage{stfloats}
\usepackage{flushend}
\usepackage{amsmath,amssymb,amsfonts,bm}
\usepackage{algorithmic}
\usepackage{algorithm}
\usepackage{array,booktabs,multirow}
\usepackage{graphicx}
\usepackage{textcomp}
\usepackage{url}
\usepackage{cite}
\usepackage{xcolor}
\usepackage[pdfusetitle]{hyperref}
\hypersetup{colorlinks=true,citecolor=blue,linkcolor=blue,urlcolor=blue}

\DeclareMathOperator{\clip}{clip}

\newcommand{\AbsDGospaDBSCANplus}{0.26}
\newcommand{\AbsDGospaGraph}{0.35}

\newcommand{\AbsDRecallDBSCANplus}{2.6}

\newcommand{\CeilingVal}{68.9\%}

\newcommand{\ContNoDoppler}{0.245}

\newcommand{\ContSoft}{0.106}
\newcommand{\ContUnion}{0.156}

\newcommand{\CovFootHiFixedSoft}{82\%}
\newcommand{\CovFootHiGraph}{95\%}
\newcommand{\CovFootLoFixedSoft}{98\%}
\newcommand{\CovFootLoGraph}{98\%}

\newcommand{\CurveGapMax}{1.10}
\newcommand{\CurveGapMean}{0.36}
\newcommand{\CurveGapMin}{0.05}
\newcommand{\CurveRecallHi}{67\%}
\newcommand{\CurveRecallLo}{45\%}
\newcommand{\CurveRecallMaxDB}{66.7\%}
\newcommand{\CurveRecallMaxProp}{76.1\%}
\newcommand{\DGospaDBSCAN}{+0.17}
\newcommand{\DGospaDBSCANCI}{[\ensuremath{-}0.08, 0.42]}

\newcommand{\DGospaDBSCANplusCI}{[0.12, 0.41]}

\newcommand{\DGospaGraphCI}{[\ensuremath{-}0.52, \ensuremath{-}0.20]}
\newcommand{\DRecallDBSCAN}{+9.3}
\newcommand{\DRecallDBSCANCI}{[7.1, 11.8]}

\newcommand{\DRecallDBSCANplusCI}{[1.2, 4.2]}
\newcommand{\DRecallGraph}{+2.1}
\newcommand{\DRecallGraphCI}{[0.9, 3.4]}

\newcommand{\EffGeomCont}{\ensuremath{-}0.060}
\newcommand{\EffGeomContCI}{[\ensuremath{-}0.080, \ensuremath{-}0.040]}

\newcommand{\EffGeomMerge}{\ensuremath{-}0.0032}

\newcommand{\EffGeomRec}{+0.3}
\newcommand{\EffGeomRecCI}{[\ensuremath{-}0.9, 1.5]}

\newcommand{\EffRecovRec}{+21.9}
\newcommand{\EffRecovRecCI}{[19.6, 24.4]}
\newcommand{\EffSoftVsHardRec}{+1.8}
\newcommand{\EffSoftVsHardRecCI}{[1.2, 2.5]}

\newcommand{\FalseRuleBirth}{253}
\newcommand{\FracStraddle}{22.5\%}

\newcommand{\FrontContDrop}{47\%}
\newcommand{\FrontContDropCI}{[28, 61]\%}
\newcommand{\FrontMergeDrop}{60\%}

\newcommand{\FrontRecGain}{5.5}
\newcommand{\FrontRecGainCI}{[2.8, 8.1]}
\newcommand{\FusDFalse}{\ensuremath{-}6.74}
\newcommand{\FusDFalseCI}{[\ensuremath{-}8.41, \ensuremath{-}5.27]}
\newcommand{\FusDFragSeq}{+20.1}
\newcommand{\FusDFragSeqCI}{[6.4, 37.0]}
\newcommand{\FusDGospa}{\ensuremath{-}0.69}
\newcommand{\FusDGospaCI}{[\ensuremath{-}0.82, \ensuremath{-}0.56]}
\newcommand{\FusDGospaVsDB}{\ensuremath{-}0.09}
\newcommand{\FusDGospaVsDBCI}{[\ensuremath{-}0.20, 0.02]}

\newcommand{\FusDLoc}{+0.070}
\newcommand{\FusDLocCI}{[\ensuremath{-}0.037, 0.183]}

\newcommand{\FusDRecall}{\ensuremath{-}0.75}
\newcommand{\FusDRecallCI}{[\ensuremath{-}1.25, \ensuremath{-}0.31]}
\newcommand{\FusDRecallVsDB}{+14.5}
\newcommand{\FusDRecallVsDBCI}{[11.5, 17.5]}

\newcommand{\FusDetRatio}{0.54}

\newcommand{\FusGospaFus}{4.04}
\newcommand{\FusGospaFusDB}{4.13}

\newcommand{\FusGospaGateHi}{4.02}
\newcommand{\FusGospaGateLo}{4.07}

\newcommand{\FusIdswDrop}{26\%}

\newcommand{\FusIdswRateFUSDB}{177}

\newcommand{\FusIdswRateFUSProp}{178}
\newcommand{\FusMultiGroups}{23,270}

\newcommand{\FusRecallFus}{60.7\%}
\newcommand{\FusRecallFusDB}{46.2\%}

\newcommand{\FusTicks}{51,230}
\newcommand{\FusUnmCen}{46.9\%}
\newcommand{\FusUnmDrop}{40\%}
\newcommand{\FusUnmFus}{34.0\%}

\newcommand{\GospaDBSCAN}{3.32}

\newcommand{\GospaPropAtDBRecall}{2.80}

\newcommand{\GospaRuleBirth}{15.3}

\newcommand{\IdswRateDBSCAN}{40}

\newcommand{\IdswRateProposed}{61}

\newcommand{\LFinal}{2}

\newcommand{\MergeUnion}{0.0100}

\newcommand{\Nboot}{10,000}
\newcommand{\NtrackStreams}{112}
\newcommand{\NtuneConfigs}{108}
\newcommand{\NvalObjects}{198,226}
\newcommand{\NvalReturns}{18.8 million}
\newcommand{\NvalScans}{137,942}
\newcommand{\NvalSeq}{28}

\newcommand{\PiOneVal}{31.1\%}
\newcommand{\RawGapMax}{+0.52}
\newcommand{\RawGapMin}{\ensuremath{-}0.15}

\newcommand{\RawRecallMax}{52.7\%}

\newcommand{\RecAllFarDB}{23.9\%}

\newcommand{\RecAllMaxDB}{55.6\%}

\newcommand{\RecAllMaxProp}{79.0\%}

\newcommand{\RecAllMinProp}{64.5\%}
\newcommand{\RecAllMovingNone}{70.2\%}
\newcommand{\RecAllMovingSoft}{81.8\%}
\newcommand{\RecBestBaseline}{46.9\%}

\newcommand{\RecGraph}{49.8\%}

\newcommand{\RecMultiFarFixedSoft}{66.1\%}
\newcommand{\RecMultiFarGraph}{85.0\%}
\newcommand{\RecMultiTenTwentyFixedSoft}{74.4\%}
\newcommand{\RecMultiTenTwentyGraph}{70.4\%}

\newcommand{\RecNoCell}{47.9\%}

\newcommand{\RecNoSparsity}{26.7\%}

\newcommand{\RecOneProp}{70.5\%}

\newcommand{\RecProp}{71.7\%}

\newcommand{\RecStraddleHard}{27.3\%}
\newcommand{\RecStraddleNone}{65.8\%}
\newcommand{\RecStraddleSoft}{39.6\%}

\newcommand{\RecUnion}{51.3\%}

\newcommand{\RhoFinal}{2}
\newcommand{\RuleBgFinal}{1.9}
\newcommand{\RuleBgHistory}{12.9}

\newcommand{\RuleBgPromote}{5.2}
\newcommand{\RuleFCFinal}{3.01}
\newcommand{\RuleFCPromote}{6.29}

\newcommand{\RuleRecOneHistory}{47.1\%}

\newcommand{\RuleRecOnePromote}{82.0\%}

\newcommand{\RuleRecPromote}{75.2\%}
\newcommand{\SelGospaFinal}{4.06}
\newcommand{\SelGospaGraph}{4.13}
\newcommand{\SelGospaHistory}{5.54}

\newcommand{\SelGospaPromote}{4.16}

\newcommand{\SensEpsMaxHi}{49.9\%}
\newcommand{\SensEpsMaxLo}{49.3\%}
\newcommand{\SensKappaContHi}{0.29}
\newcommand{\SensKappaContLo}{0.06}
\newcommand{\SensKappaHi}{50.9\%}
\newcommand{\SensKappaLo}{42.2\%}

\newcommand{\SensVzeroHi}{50.9\%}
\newcommand{\SensVzeroLo}{49.7\%}
\newcommand{\SensWzeroContHi}{0.18}
\newcommand{\SensWzeroContLo}{0.06}
\newcommand{\SensWzeroHi}{51.8\%}
\newcommand{\SensWzeroLo}{44.9\%}
\newcommand{\TsAttrAgree}{96.2\%}
\newcommand{\TsBetterDB}{44}

\newcommand{\TsContDBplusTwo}{0.34}
\newcommand{\TsContProp}{0.42}
\newcommand{\TsDeltaDB}{+14.9}
\newcommand{\TsDeltaDBCI}{[12.9, 16.8]}
\newcommand{\TsDeltaDBplus}{\ensuremath{-}5.2}
\newcommand{\TsDeltaDBplusCI}{[\ensuremath{-}6.2, \ensuremath{-}4.3]}
\newcommand{\TsDeltaGraphDB}{+1.4}
\newcommand{\TsDeltaGraphDBCI}{[0.7, 2.1]}
\newcommand{\TsEpsDB}{2}
\newcommand{\TsEpsDBplus}{1.75}

\newcommand{\TsObjects}{37,783}
\newcommand{\TsPiOne}{39.2\%}
\newcommand{\TsRecDB}{20.5\%}
\newcommand{\TsRecDBplus}{40.6\%}
\newcommand{\TsRecDBplusTwo}{40.3\%}

\newcommand{\TsRecProp}{35.4\%}
\newcommand{\TsRecPropCI}{[32.2, 38.2]}
\newcommand{\TsScenes}{45}
\newcommand{\TsScenesTotal}{75}
\newcommand{\TsSigmaR}{0.22}
\newcommand{\TsStaticWithin}{84\%}
\newcommand{\TsThetaC}{1.2}
\newcommand{\TsThetaE}{1.68}
\newcommand{\TsThetaMax}{45}
\newcommand{\TunedSettings}{DBSCAN: $\epsilon$=2.0, $M$=2; OPTICS: $M$=2, $\xi$=0.1; HDBSCAN: min.\ size=2, $M$=1; Range-banded: $\epsilon$=1.5/2.5/3.5 m; Velocity-aided: $w$=2.0, $\epsilon$=2.5; Grid-based: $\epsilon_r$=2.5, $c_w$=1.0, $n_\theta$=2.0}
\newcommand{\WinsOverDB}{28}

\newcommand{\ClusteringTableRows}{%
DBSCAN & 0.450 & \textbf{0.942} & 0.343 & 0.0157 & 1.06 & 0.000 & +26.7 [23.8, 29.6]\\
OPTICS & 0.339 & 0.775 & 0.159 & \textbf{0.0004} & 2.22 & 0.000 & +37.8 [34.9, 41.0]\\
HDBSCAN & 0.358 & 0.814 & 0.202 & 0.0008 & 2.42 & 0.000 & +35.9 [32.9, 39.1]\\
Range-banded & 0.441 & 0.906 & 0.221 & 0.0062 & 1.18 & 0.000 & +27.6 [24.5, 30.7]\\
Velocity-aided & 0.469 & 0.917 & 0.287 & 0.0179 & \textbf{0.86} & 0.000 & +24.8 [22.0, 27.7]\\
Grid-based & 0.462 & 0.940 & 0.327 & 0.0164 & 1.14 & 0.000 & +25.5 [22.8, 28.3]\\
\midrule
DBSCAN$^{+}$ & 0.714 & 0.917 & 0.157 & 0.0070 & 2.95 & \textbf{0.759} & +0.3 [$-$0.9, 1.5]\\
Proposed, graph only & 0.498 & 0.901 & 0.106 & 0.0053 & 1.14 & 0.000 & +21.9 [19.6, 24.4]\\
Proposed & \textbf{0.717} & 0.901 & \textbf{0.097} & 0.0038 & 3.01 & 0.705 & ---\\
}

\newcommand{\TrackingTableRows}{%
DBSCAN (tuned) & 3.32 & 61.3 & 1.29 & 3.60 & 15.95 & 5,810 & 4,564\\
DBSCAN$^{+}$ & 3.23 & 68.0 & 1.02 & 2.98 & 17.20 & 9,767 & 4,005\\
Proposed, graph only & 3.84 & 68.5 & 1.24 & 3.04 & 21.69 & 9,591 & 4,306\\
Proposed & 3.49 & 70.6 & 1.07 & 2.80 & 19.43 & 9,653 & 4,272\\
}

\newcommand{\FusionTableRows}{%
Independent & 4.78 & 59.0 & 1.95 & 12.62 & 15.90 & 21,701 & 5,312 & 47.5\\
Central & 4.72 & 61.5 & 1.76 & 11.99 & 16.25 & 20,631 & 4,854 & 46.9\\
Grouped fusion & 4.04 & 60.7 & 1.83 & 12.23 & 9.51 & 15,267 & 5,417 & 34.0\\
}

\ExplSyntaxOn
\NewDocumentCommand{\PrintTunedSettings}{}
  {
    \tl_set:No \l_tmpa_tl { \TunedSettings }
    \tl_replace_all:Nnn \l_tmpa_tl { ; } { ), }
    \exp_args:NNx \tl_replace_all:Nnn \l_tmpa_tl
      { \c_colon_str \c_space_tl } { ~( }
    \tl_replace_all:Nnn \l_tmpa_tl { Range-banded } { range-banded~DBSCAN }
    \tl_replace_all:Nnn \l_tmpa_tl { Velocity-aided } { velocity-aided~DBSCAN }
    \tl_replace_all:Nnn \l_tmpa_tl { Grid-based } { and~grid-based~DBSCAN }
    \tl_use:N \l_tmpa_tl )
  }
\ExplSyntaxOff

\begin{document}

\title{\texorpdfstring{\fontsize{18}{28}\selectfont}{}%
Resolution-Aware Graph Clustering With Doppler-Consistent Temporal Recovery for Multi-Radar Automotive Tracking}

\author{Honglin~He and Minti~Liu%
\thanks{Corresponding author: Minti Liu.}%
\thanks{H. He is with Sichuan University, Chengdu, China.}%
\thanks{M. Liu is with the School of Electrical, Computer and Telecommunications Engineering, University of Wollongong, Wollongong, NSW 2522, Australia (e-mail: {\nolinkurl{mintil@uow.edu.au}}).}}

\markboth{}{}

\maketitle

\begin{abstract}
Sparse automotive radar returns make it difficult to form reliable object measurements for tracking. A fixed clustering radius can fragment distant objects or link moving returns to stationary clutter, while a minimum cluster size can exclude single-return objects. We propose a training-free front end that sets a per-return neighborhood radius from local resolution and point spacing, links returns only if the links are reciprocal and Doppler-consistent, and uses recent scans to recover isolated moving returns. For multi-radar tracking, a common-clock stage groups pairwise-compatible asynchronous measurements from distinct radars and fuses each group in information form. On the 28 official RadarScenes validation sequences, the front end recovers \RecProp\ of annotated object observations at an intersection-over-union threshold of 0.75, compared with \RecBestBaseline\ for the best of six baselines tuned on training data. At matched recovery, the adaptive radius reduces background contamination by \FrontContDrop\ relative to a fixed-radius sweep with the same Doppler and recovery rules. With the selected single-radar tracker settings, the proposed system reduces the generalized optimal sub-pattern assignment (GOSPA) score by \CurveGapMean~m on average at matched recall over the range shared with tuned DBSCAN. Grouped fusion reduces identity switches by \FusIdswDrop\ and the number of unmatched track outputs by \FusUnmDrop\ relative to ungrouped central tracking, with a small decrease in recall. On MAN TruckScenes, the front end achieves higher recovery than DBSCAN at its best tested radius after updating only the sensor-dependent scales. Recovery remains below that of the fixed-radius variant with the same Doppler and temporal recovery rules.
\end{abstract}


\section{Introduction}
\label{sec:intro}

\IEEEPARstart{A}{utomotive} radars report sparse detections with range, azimuth, ego-motion-compensated radial velocity, and radar cross section (RCS) \cite{patole2017automotive}. Clustering these detections yields object-level measurements for tracking. DBSCAN, OPTICS, and HDBSCAN form clusters without a prescribed object count \cite{ester1996dbscan,ankerst1999optics,campello2013hdbscan}. Radar-specific extensions use range--azimuth grids to account for sensor geometry \cite{kellner2012grid}, adapt neighborhoods to nearest-neighbor spacing for contour estimation \cite{schlichenmaier2016adaptive}, or constrain the selection of clusters from a density hierarchy \cite{malzer2021constraint}. Adaptive elliptical neighborhoods combine distance and velocity thresholds for roadside radar \cite{zhang2024adaptive}. A radius estimated from neighbor statistics adapts to density changes between frames, with one spatial scale per frame \cite{ng2025statistical}.

Doppler supplies a cue for separating returns that are close in space. It can be included directly in range--angle clustering \cite{wagner2015modification} or used to split clusters that contain adjacent objects with different velocity profiles \cite{schlichenmaier2019velocity}. Filtering stationary returns before two-stage clustering reduces the amount of background data to be grouped \cite{scheiner2019multistage}. Such filtering can also remove returns from slow or crossing targets whose compensated radial speeds are near zero. Learned alternatives include instance segmentation and object detection from radar point clouds \cite{liu2023instance,scheiner2021object}, as well as separation of moving and stationary returns \cite{zhu2026redefining}.

Extended-object trackers can use cluster centroids and spatial scatter to estimate kinematics and extent \cite{granstrom2017extended,sarkar2026extended}. Cooperative radar networks have also used joint clustering for contour and motion estimation \cite{schlichenmaier2023network}. For asynchronous sensors, information-form track fusion combines estimated object states \cite{aeberhard2012track}, while ego-motion fusion combines estimates of the host vehicle's motion \cite{zhu2025deepegoplus}. Overlapping fields of view create a separate association problem at the cluster level. Radars can observe the same object at different times, so the fusion stage must identify which asynchronous cluster measurements represent the same object before a track update.

Three problems limit fixed-radius, single-scan clustering. First, the spacing between adjacent azimuth cells grows with range and off-boresight angle. A radius that separates nearby objects can fragment a distant one. Second, spatial proximity alone can attach stationary clutter to a moving object, and a hard Doppler partition can break links within an object when its radial velocities lie on both sides of the threshold. Third, a two-return minimum prevents recovery of objects observed by a single return in the current scan, even when recent scans contain consistent evidence.

We cluster each radar's returns with a training-free front end, then group and fuse the resulting measurements for common-clock tracking. The common-clock tracker uses an interacting multiple model (IMM) \cite{blom1988imm}. Both the single-radar and common-clock trackers use a supervised classifier for track initiation. Clustering, single-radar tracking, and multi-radar fusion are evaluated on the official RadarScenes validation split \cite{schumann2021radarscenes}, with the generalized optimal sub-pattern assignment (GOSPA) metric used for tracking \cite{rahmathullah2017gospa}. MAN TruckScenes provides a separate evaluation of front-end transfer across sensors \cite{fent2024truckscenes}.

\begin{figure*}[!t]
	\centering
	\includegraphics[width=\textwidth]{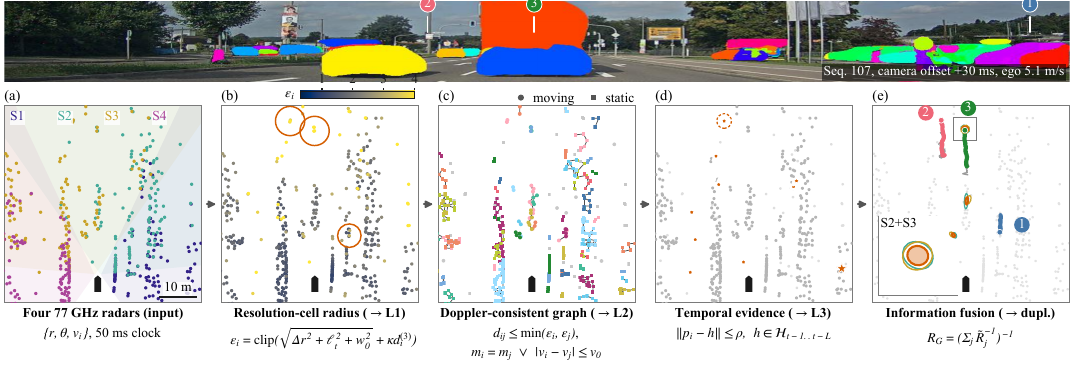}
	\caption{Tracking pipeline for one frame, with a $54\times54$~m radar window below the camera views. (a)~Four-radar returns. (b)~Radius field. (c)~Doppler-consistent graph and clusters. (d)~Singleton recovery. (e)~Fused measurements and 3.5~s track histories, with annotated trajectories in gray. Data from RadarScenes \cite{schumann2021radarscenes} (CC BY-NC-SA 4.0).}
	\label{fig:overview}
\end{figure*}

The main contributions can be summarized as follows.
\begin{enumerate}
\item We compute a radius for each return by combining the local resolution-cell diagonal and a scatterer-spread scale in quadrature, adding a sparsity term based on the distance to the third-nearest return, and clipping the result to preset bounds. A graph edge must satisfy both endpoint radii, so the tighter neighborhood limits links at dense--sparse boundaries.
\item We use a Doppler test that accepts same-state pairs and allows cross-state pairs within a radial-velocity tolerance. An isolated moving return is recovered if any of the preceding $L$ scans of the same radar contains a moving return within the spatial gate. The analysis gives separate promotion probabilities for Poisson clutter and object evidence.
\item We assign cluster measurements to 50~ms windows and inflate their covariances according to measurement age. Greedy complete-linkage grouping requires all pairs to pass the compatibility gate and allows at most one measurement per radar. Information-form fusion supplies one position measurement and covariance per group to the common-clock tracker.
\end{enumerate}

The remainder of this paper is structured as follows. Section~\ref{sec:problem} introduces the radar measurement model and identifies the limits of fixed-radius clustering. Section~\ref{sec:method} describes the proposed clustering, temporal recovery, tracking, and fusion methods. Section~\ref{sec:results} presents the experimental protocol and reports the clustering, tracking, fusion, and cross-sensor results. Section~\ref{sec:conclusion} summarizes the findings and identifies remaining calibration and validation needs.

\section{Problem Formulation}
\label{sec:problem}

\subsection{Measurement Model}
A scan of radar $s$ at time $t$ contains the returns $\mathcal P=\{\bm x_i\}_{i=1}^{N}$, with $\bm x_i=(\bm p_i,r_i,\theta_i,v_i,\varsigma_i)$. Here $\bm p_i\in\mathbb R^2$ is the position in a common ground frame, $(r_i,\theta_i)$ are range and azimuth in the sensor frame, $v_i$ is the ego-motion-compensated radial velocity, and $\varsigma_i$ is the RCS. For a return of object $o(i)$, the measured position is $\bm p_i=\bm q_{o(i)}+\bm\delta_i+\bm e_i$, where $\bm q_{o(i)}$ is an object reference point, $\bm\delta_i$ is the offset of the scattering center, and $\bm e_i$ is the measurement error.

The range resolution is $\Delta_r$. We approximate the degradation in azimuth resolution away from boresight by the clipped linear model
\begin{equation}
a(\theta) = \Delta_{\theta}^{\mathrm c}
  + \bigl(\Delta_{\theta}^{\mathrm e}-\Delta_{\theta}^{\mathrm c}\bigr)
  \min\!\left(\frac{|\theta|}{\theta_{\max}},1\right),
\label{eq:atheta}
\end{equation}
where $\Delta_{\theta}^{\mathrm c}$ and $\Delta_{\theta}^{\mathrm e}$ are the angular resolutions at boresight and at the reference off-axis angle $\theta_{\max}$, respectively. With $a(\theta)$ in radians, the tangential footprint is $\ell_t(r,\theta)=r\,a(\theta)$. The task is to group returns into disjoint index sets $\mathcal C=\{C_k\}$, ideally one set $T_o=\{i:o(i)=o\}$ per moving object. Returns can remain unassigned. The clusters from asynchronous radars then provide measurements for tracking.

\subsection{Three Structural Limits of Fixed-Radius Clustering}
\label{sec:limits}
DBSCAN \cite{ester1996dbscan} uses the Euclidean distance $d_{ij}=\lVert\bm p_i-\bm p_j\rVert_2$. A return $i$ is a core point when its neighborhood of radius $\epsilon$ contains at least $M$ returns, including $i$ itself. The connected components of the core graph determine the core of each cluster. The fixed spatial radius and minimum support lead to three limits.

\emph{L1) Resolution-limited fragmentation.} Consider two adjacent azimuth-cell centers at the same range $r$, with local angular spacing $a(\theta)$. The law of cosines gives their chord length
\begin{equation}
d_{\mathrm{cell}}=2r\sin\!\bigl(a(\theta)/2\bigr)
  \approx r\,a(\theta)=\ell_t(r,\theta).
\label{eq:cell-spacing}
\end{equation}
The approximation is first order in the angular spacing expressed in radians. A fixed spatial radius admits this pair only if $d_{\mathrm{cell}}\le\epsilon$. This yields the \emph{fragmentation range} $r^\star(\theta)=\epsilon/a(\theta)$ under the footprint approximation. The range marks a direct-link limit for adjacent cell centers. Other returns can still connect the same cells through a path, and increasing $\epsilon$ can also link nearby objects.

\emph{L2) Doppler-blind adjacency.} A spatial edge can merge object returns and adjacent stationary clutter. If a cluster contains $n_o$ object returns with centroid $\bar{\bm p}_o$ and $n_b$ background returns with centroid $\bar{\bm p}_b$, its centroid $\bar{\bm p}_{\mathrm{mix}}$ satisfies
\begin{equation}
\bar{\bm p}_{\mathrm{mix}}-\bar{\bm p}_o
 = \frac{n_b}{n_o+n_b}(\bar{\bm p}_b-\bar{\bm p}_o).
\label{eq:centroid-shift}
\end{equation}
The shift follows by taking the weighted mean of the two centroids. It depends on both the clutter fraction and the displacement of the background centroid.

\emph{L3) Single-return ceiling.} Let $\pi_1$ denote the fraction of scored object observations with $|T_o|=1$. For a rule with a minimum output-cluster size of $M\ge2$, any matched cluster $C$ has $|T_o\cap C|\le1$ and $|T_o\cup C|\ge M$. Its intersection over union (IoU) is at most $1/M\le0.5$. At the recovery threshold of 0.75, these observations contribute zero to the recovered count, even when a match exists. Even perfect recovery of all other observations gives
\begin{equation}
\mathrm{Rec}\le 1-\pi_1.
\label{eq:ceiling}
\end{equation}
This bound applies within each sequence and to the equal-sequence mean when $\pi_1$ uses the same weighting.

\section{Resolution-Aware Clustering and Multi-Radar Tracking}
\label{sec:method}
The training-free front end in Fig.~\ref{fig:overview} processes each radar's scans separately (Algorithm~\ref{alg:frontend}). Its cluster measurements support single-radar tracking and feed the common-clock fusion stage (Algorithm~\ref{alg:fusion}).

\subsection{Resolution-Aware Graph Clustering}
\label{sec:graph-clustering}

\subsubsection{Resolution-Cell Radius Field}
\label{sec:radius}
The neighborhood radius $\epsilon_i$ of return $i$ is
\begin{equation}
\begin{aligned}
\epsilon_i = {} & \clip\!\Bigl(\sqrt{\Delta_r^2+\ell_t(r_i,\theta_i)^2+w_0^2}\\
  & \qquad {}+\kappa\,d^{(3)}_i,\ \epsilon_{\min},\ \epsilon_{\max}\Bigr),
\end{aligned}
\label{eq:eps}
\end{equation}
where $\clip(x,a,b)$ clips $x$ to $[a,b]$. Here $d^{(3)}_i$ is the distance from $\bm p_i$ to its third-nearest other return. In shorter scans we use the farthest available neighbor, and set the distance to zero when $i$ is the only return. The first term combines the diagonal of a locally linearized range--azimuth cell with a scatterer-spread scale $w_0$. The second term widens the neighborhood where returns are sparse. Since the argument of the clip is at least $\ell_t(r_i,\theta_i)$ for $\kappa\ge0$, clipping gives
\begin{equation}
\epsilon_i\ge\min\bigl(\ell_t(r_i,\theta_i),\epsilon_{\max}\bigr).
\label{eq:radius-lower-bound}
\end{equation}
A pair passes both spatial gates whenever its distance is at most the lower bound in \eqref{eq:radius-lower-bound} for each endpoint. In the local model with equal footprints $\ell_t$, the chord in \eqref{eq:cell-spacing} is at most $\ell_t$ because $2\sin(a/2)\le a$ for $a\ge0$. Therefore adjacent cell centers pass both spatial gates when $\ell_t\le\epsilon_{\max}$. The corresponding range $\epsilon_{\max}/a(\theta)$ exceeds 100~m for the RadarScenes constants. This is a sufficient spatial condition for the modeled pair. Graph connectivity also depends on the positions of the observed returns and on the Doppler test.

\begin{figure*}[!t]
\centering
\includegraphics[width=\textwidth]{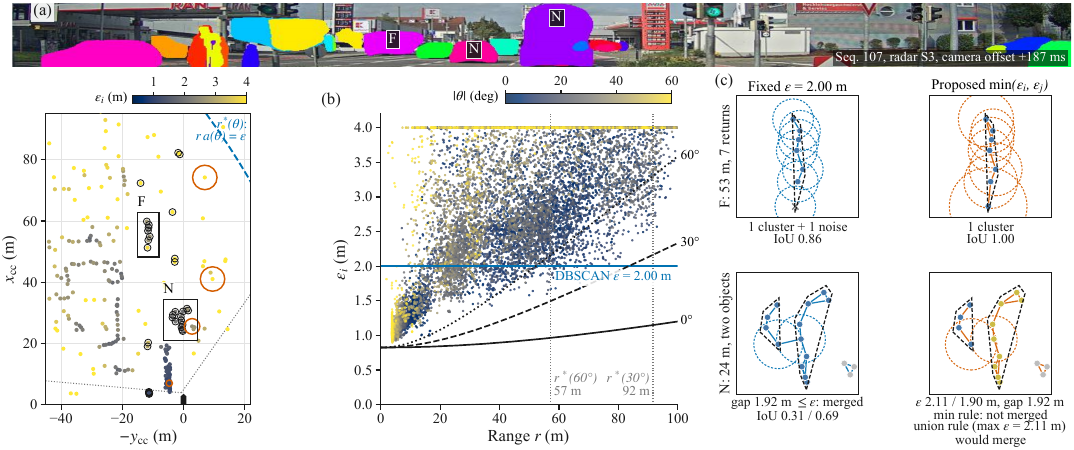}
\caption{Radius field and reciprocal links. (a)~Radius map with annotated moving returns (rings) and the fixed-radius fragmentation limit (dashed). (b)~Radii from 41 scans with cell-model curves and the fixed radius. (c)~Fixed and adaptive links for a distant truck (F) and nearby objects (N). Data from RadarScenes \cite{schumann2021radarscenes} (CC BY-NC-SA 4.0).}
\label{fig:radius}
\end{figure*}

\subsubsection{Mutual Graph With Doppler-Consistent Adjacency}
\label{sec:graph}
The Doppler state $m_i$ is 1 when $|v_i|\ge v_0$ and 0 otherwise. The scan graph is undirected, with vertex set $\mathcal V=\{1,\ldots,N\}$. Its Doppler indicator and edge set are
\begin{subequations}\label{eq:mutual-graph}
\begin{align}
c_{ij} &= \mathbf 1\bigl[m_i=m_j \ \lor\ |v_i-v_j|\le v_0\bigr], \label{eq:cij}\\
\mathcal E &= \bigl\{\{i,j\}: i<j,\ 
  d_{ij}\le\min(\epsilon_i,\epsilon_j),\ c_{ij}=1\bigr\}.
\label{eq:edges}
\end{align}
\end{subequations}
The two tests are symmetric in $i$ and $j$. The inequality $i<j$ represents each edge once. Components of $(\mathcal V,\mathcal E)$ with at least two vertices form the single-scan clusters.

\emph{Reciprocal neighborhood.} An edge requires each return to lie within the other's neighborhood. The smaller radius therefore governs each candidate edge, limiting links across boundaries between dense and sparse regions. In Fig.~\ref{fig:radius}(c), the fixed radius misses one of seven returns from a truck at 53~m and joins two objects at 24~m across a 1.92~m gap. The radius field connects all seven truck returns, and reciprocal linking keeps the nearby objects separate because the smaller endpoint radius is 1.90~m.

\emph{Cross-state edges.} For a pair in different states, \eqref{eq:cij} requires $|v_i-v_j|\le v_0$. If $|v_i|<v_0$ and $j$ is moving, the triangle inequality gives $|v_j|\le |v_i|+v_0<2v_0$. This limits direct cross-state links while allowing plausible links near the threshold. Same-state pairs pass the Doppler test regardless of their velocity difference, and a connected component may contain both states through a path of accepted edges.

\subsection{Temporal Evidence Recovery}
\label{sec:recovery}
\begin{figure*}[!t]
\centering
\includegraphics[width=\textwidth]{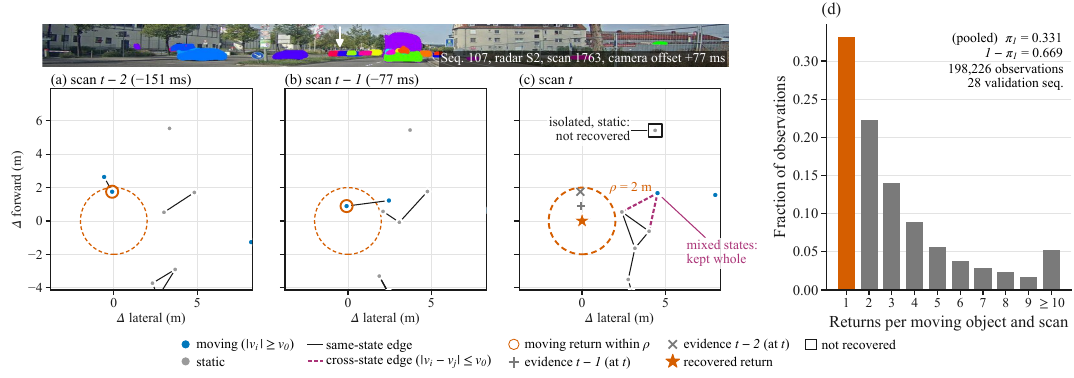}
\caption{Temporal recovery and Doppler-consistent links. (a)--(c)~Three scans of the same 12~m window. The star marks the recovered singleton, and dashed edges link returns across the Doppler threshold. (d)~Return counts per object observation pooled over the validation split. Data from RadarScenes \cite{schumann2021radarscenes} (CC BY-NC-SA 4.0).}
\label{fig:recovery}
\end{figure*}

An isolated moving return may represent an object or clutter. The recovery rule tests for support in the previous $L$ scans of the same radar. Here $t$ denotes a scan index. The buffer $\mathcal H_t$ stores the positions of the moving returns in scan $t$, with unavailable histories treated as empty. An isolated return $i$ with $m_i=1$ becomes a singleton cluster if
\begin{equation}
\begin{aligned}
&\exists\,\tau\in\{1,\ldots,L\},\ \exists\,\bm h\in\mathcal H_{t-\tau}\\
&\qquad\text{such that } \lVert\bm p_i-\bm h\rVert_2\le\rho.
\end{aligned}
\label{eq:recovery}
\end{equation}
The rule allows recovery above \eqref{eq:ceiling}. In Fig.~\ref{fig:recovery}(a)--(c), an isolated return from a car at 51.6~m is recovered in scan $t$ because moving returns in scans $t-1$ and $t-2$ lie within $\rho$. Cross-state edges keep a three-return object in one cluster, and the isolated stationary return remains unclustered.

The model conditions on a current isolated moving return and assumes that all $L$ history scans are available. Under a clutter-only hypothesis, suppose the moving background returns in the search disk follow an independent homogeneous Poisson process in each scan, with intensity $\lambda_c$ per unit area in the ground plane. The gate count in each scan then has Poisson mean $\lambda_c\pi\rho^2$. For an object return, write $p_\tau$ for the probability of at least one moving return from that object inside the gate at lag $\tau$. This probability includes both detection and spatial gate entry. With independent scans, taking the complements of the no-hit events gives
\begin{subequations}\label{eq:oc}
\begin{align}
P_{\mathrm{fa}} &= 1-\exp(-L\lambda_c\pi\rho^2),
  \label{eq:clutter-promotion}\\
P_{\mathrm{obj}} &= 1-\prod_{\tau=1}^{L}(1-p_\tau).
  \label{eq:object-promotion}
\end{align}
\end{subequations}
If $p_\tau=p_d$ at every lag, object evidence gives $P_{\mathrm{obj}}=1-(1-p_d)^L$. If the object and clutter histories are also independent, either source can support a current object return. Its total promotion probability in that model is $1-(1-P_{\mathrm{fa}})(1-P_{\mathrm{obj}})$. In the experiments, returns from other objects or recurring clutter can support a clutter promotion, and dependence between scans can affect the observed rate.

\subsection{Cluster Measurements, Gating, and Association}
\label{sec:tracker}
For a cluster $C_j$ with $n_j$ returns, the position measurement is the centroid $\bm z_j=n_j^{-1}\sum_{i\in C_j}\bm p_i$. At a fixed scan pose, let $\bm U_s$ be the rotation from radar $s$ to the ground frame. Differentiating the rotated polar map $\bm U_s(r_i\cos\theta_i,r_i\sin\theta_i)^{\mathsf T}$ gives the Jacobian $\bm J_i$. Under a first-order perturbation model with uncorrelated range and azimuth errors, the per-return covariance is
\begin{subequations}\label{eq:meas}
\begin{align}
\bm J_i &= \bm U_s
  \begin{bmatrix}
  \cos\theta_i & -r_i\sin\theta_i\\
  \sin\theta_i & r_i\cos\theta_i
  \end{bmatrix}, \label{eq:polar-jacobian}\\
\bm R_i^{\mathrm{pt}} &=
  \bm J_i\,\operatorname{diag}(\sigma_r^2,\sigma_{\theta,i}^2)\,
  \bm J_i^{\mathsf T}. \label{eq:point-covariance}
\end{align}
\end{subequations}
The pose translation drops out of this derivative. RadarScenes uses $\sigma_r=0.15$~m and $\sigma_{\theta,i}=a(\theta_i)$ in radians as nominal polar uncertainty scales.

Treating cluster membership as fixed and neglecting inter-return error correlations, the covariance of the averaged measurement error is $n_j^{-2}\sum_{i\in C_j}\bm R_i^{\mathrm{pt}}$. We augment it with an empirical spread term to reflect the uncertainty in using a return centroid as an object position. This gives the working covariance
\begin{equation}
\bm R_j = \frac{1}{n_j^2}\sum_{i\in C_j}\bm R_i^{\mathrm{pt}}
  + \frac{1}{n_j}\bm\Sigma_j + \sigma_0^2\bm I,
\label{eq:cluster-covariance}
\end{equation}
where $\bm\Sigma_j$ is the empirical covariance of the member positions and is zero for a singleton. The spread term can include measurement scatter. The floor with $\sigma_0=0.05$~m ensures positive definiteness because the other terms are positive semidefinite.

The single-radar tracker propagates planar position and velocity with a constant-velocity model. The common-clock tracker uses an interacting multiple model (IMM) \cite{blom1988imm} with constant-velocity, constant-acceleration, and coordinated-turn modes. Its common state includes planar acceleration. The fixed turn rate is zero in this evaluation. For single-radar track $k$ and measurement $j$, the innovation is $\bm\nu_{kj}=\bm z_j-\bm H\hat{\bm x}_k^-$, where $\bm H$ selects planar position. For a correct match, model its errors as the projected prediction error, cluster measurement error, and a first-order time-alignment error $\hat{\bm v}_k^-\delta\tau$. With independent zero-mean errors, fixed predicted velocity $\hat{\bm v}_k^-$, and time-error variance $\sigma_\tau^2$, covariance addition gives
\begin{equation}
\bm S_{kj} = \bm H\bm P_k^-\bm H^{\mathsf T}+\bm R_j
  +\sigma_\tau^2\hat{\bm v}_k^-(\hat{\bm v}_k^-)^{\mathsf T},
\label{eq:innovation-covariance}
\end{equation}
where $\bm P_k^-$ is the predicted state covariance and $\sigma_\tau=0.03$~s. If a correct-match innovation is zero-mean Gaussian with covariance $\bm S_{kj}$, whitening gives $d_{kj}^2=\bm\nu_{kj}^{\mathsf T}\bm S_{kj}^{-1}\bm\nu_{kj}\sim\chi^2_2$. A confirmed track admits a pair if $d_{kj}^2\le\gamma_k$. We scale the nominal 0.99 quantile to obtain
\begin{equation}
\gamma_k = \chi^2_{2,0.99}\,f_{\mathrm m}(\mu_k)\,f_{\Delta}(\Delta t_k).
\label{eq:gate-threshold}
\end{equation}
The miss factor $f_{\mathrm m}(\mu_k)$ is $1+0.25\mu_k$ clipped to $[1,2.5]$, where $\mu_k$ counts consecutive misses. The interval factor $f_{\Delta}(\Delta t_k)$ is the larger of $\Delta t_k/\Delta t_0$ and $\Delta t_0/\Delta t_k$, clipped to $[1,3]$, with nominal interval $\Delta t_0=0.1$~s. These factors adapt the gate and change its nominal coverage. Tentative tracks use $\gamma_k=9.49$. Given the admitted pairs, single-radar association solves
\begin{equation}
\min_{\mathcal A}\left[
  \sum_{(k,j)\in\mathcal A}\frac{d_{kj}^2}{\gamma_k}
  + c_{\mathrm m}\,\bigl|\{k:k\text{ is unmatched}\}\bigr|
\right]
\label{eq:assign}
\end{equation}
over one-to-one partial assignments $\mathcal A$ \cite{kuhn1955hungarian}. Removing an assigned pair frees its measurement and changes the objective by the miss penalty minus the pair cost. Thus, any pair with cost above $c_{\mathrm m}$ is absent from an optimum. With $c_{\mathrm m}=1$, normalization puts every admitted cost in $[0,1]$ and avoids this additional rejection. Competition for a measurement can still leave an admissible track unmatched. Under raw costs, the additional necessary condition for assignment is $d_{kj}^2\le c_{\mathrm m}$.

To start a single-radar track, an unmatched front-end cluster must have a calibrated birth score $b(\bm\phi_j)\ge\beta$, with $\beta=0.5$ unless specified otherwise. The 16 features describe return count, extent, density, RCS and Doppler statistics, sensor geometry, and the local clustering settings. Recovered singleton clusters enter as cluster measurements. When pooling is enabled, still-unclustered returns with $|v_i|\ge0.5$~m/s require two observations before entering the tracker. The pool predicts the position as $\bm z_{\mathrm{last}}+\hat{\bm v}\Delta t$, where $\hat{\bm v}$ starts at zero and is updated from successive planar displacements. For $0<\Delta t\le0.35$~s, the pool links observations within a radius of $1.25~\mathrm{m}$ plus the elapsed time $\Delta t$ multiplied by the speed $\lVert\hat{\bm v}\rVert$ capped at $35~\mathrm{m/s}$. Tentative tracks require three hits in five updates and a minimum displacement of 0.15~m for confirmation. Confirmed tracks are deleted after five consecutive misses.

\subsection{Common-Clock Grouping and Information Fusion}
\label{sec:fusion}
The four radars sample asynchronously with overlapping fields of view, so several radars can contribute measurements of one object within a single clock window. We use a common clock with period $T_c=50$~ms. At tick $t_k$, the buffer $\mathcal B_k$ holds measurements with $t_j\in[t_k-T_c,t_k)$ that pass the front-end-specific classifier at $\beta=0.5$. We retain each observed centroid and inflate its covariance to $\tilde{\bm R}_j=\bm R_j+q(t_k-t_j)\bm I$, with $q=1~\mathrm{m}^2/\mathrm{s}$. The inflation treats measurement age as additional isotropic uncertainty. For two observations of the same position at the tick, the working model assumes independent zero-mean errors. Their difference then has covariance $\tilde{\bm R}_a+\tilde{\bm R}_b$. Gaussian errors give a nominal $\chi^2_2$ law for the squared whitened difference. Two measurements from different radars are compatible when
\begin{equation}
(\bm z_a-\bm z_b)^{\mathsf T}
  \bigl(\tilde{\bm R}_a+\tilde{\bm R}_b\bigr)^{-1}
  (\bm z_a-\bm z_b)\le\chi^2_{2,0.99}.
\label{eq:xgate}
\end{equation}
Object motion within the window can shift the difference mean, and shared errors can introduce cross-covariance terms. The quantile in \eqref{eq:xgate} therefore sets a nominal gate for the working model. Each group $\mathcal G\subseteq\mathcal B_k$ contains at most one measurement per radar. A candidate enters only if it passes \eqref{eq:xgate} against every current member, so the all-pairs condition holds after each addition. This greedy complete-linkage pass uses descending quality order, with ties resolved by measurement identifier. Let $D_j$ be the cluster diameter, $\bar r_j$ its mean range, and $s_j^{\mathrm{RCS}}$ and $s_j^v$ its population standard deviations of RCS and radial velocity in dBsm and m/s, respectively. With distances in meters, the point density is $\delta_j=n_j/[\pi\max(D_j/2,0.1)^2]$ and the range-dependent scale is $h_j=\max(1,0.8+0.03\bar r_j)$. The heuristic quality score used to order candidates is
\begin{equation}
\eta_j = \frac{\min(1,n_j/3)\,e^{-D_j/h_j}\,(1-0.5e^{-\delta_j/2})}
              {1+0.02s_j^{\mathrm{RCS}}+0.05s_j^v}.
\label{eq:quality-score}
\end{equation}
For a fixed group, model each measurement as $\bm z_j=\bm x+\bm e_j$ for a common position $\bm x$, with independent zero-mean errors of covariance $\tilde{\bm R}_j$. With $\bm W_j=\tilde{\bm R}_j^{-1}$, the weighted least-squares objective is
\begin{equation}
J_{\mathcal G}(\bm x)=\frac12\sum_{j\in\mathcal G}
  (\bm x-\bm z_j)^{\mathsf T}\bm W_j(\bm x-\bm z_j).
\label{eq:fusion-objective}
\end{equation}
It is also the negative log-likelihood up to a constant under the Gaussian model. Setting the gradient to zero gives $\sum_{j\in\mathcal G}\bm W_j(\bm x-\bm z_j)=\bm 0$. The solution and its model covariance are
\begin{subequations}\label{eq:info}
\begin{align}
\bm R_{\mathcal G} &=
  \left(\sum_{j\in\mathcal G}\tilde{\bm R}_j^{-1}\right)^{-1},
  \label{eq:fused-covariance}\\
\bm z_{\mathcal G} &= \bm R_{\mathcal G}
  \sum_{j\in\mathcal G}\tilde{\bm R}_j^{-1}\bm z_j.
  \label{eq:fused-centroid}
\end{align}
\end{subequations}
Under the independent-error model, $\sum_{j\in\mathcal G}\bm W_j\tilde{\bm R}_j\bm W_j=\sum_{j\in\mathcal G}\bm W_j$. Left- and right-multiplication by $\bm R_{\mathcal G}$ gives the inverse-information covariance in \eqref{eq:fused-covariance} \cite{rao1993decentralized}. Each remaining information term is positive semidefinite, so $\bm R_{\mathcal G}^{-1}\succeq\tilde{\bm R}_j^{-1}$ for any member. Inversion reverses this order and gives $\bm R_{\mathcal G}\preceq\tilde{\bm R}_j$. This is a contraction of the reported covariance under the model. Actual errors can depend on data-dependent grouping, residual motion, shared pose errors, or differences in the observed scatterers. Conservative fusion rules can account for unknown cross-correlations \cite{julier1997nondivergent}.

At each tick, the common-clock tracker receives one measurement per group and applies a fixed position gate ($\chi^2_{2,0.99}$). Confirmation requires at least two hits in the last three ticks and a cumulative hit score of at least two. Evidence from a recovered singleton contributes 0.5 to the hit score. Tracks expire after three consecutive misses. A tentative track supported only by recovered singletons expires after one miss.

\begin{figure}[!t]
\centering
\includegraphics[width=\columnwidth]{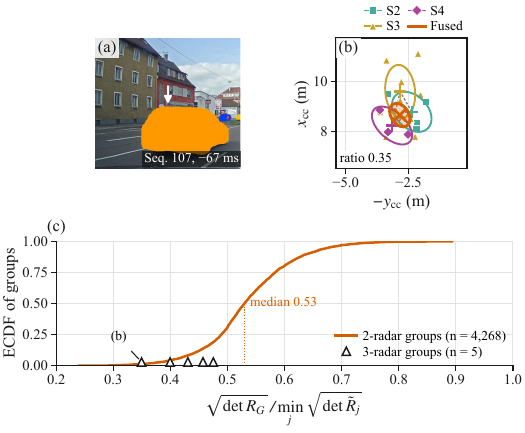}
\caption{Common-clock fusion at one 50~ms tick. (a)~Camera view. (b)~Three radar measurements with age-adjusted $2\sigma$ covariance ellipses and the fused ellipse (orange). (c)~Empirical cumulative distribution of fused-to-smallest-member $\sqrt{\det\bm R}$ ratios for multi-radar groups in the sequence. Data from RadarScenes \cite{schumann2021radarscenes} (CC BY-NC-SA 4.0).}
\label{fig:fusion}
\end{figure}

\begin{algorithm}[!t]
\caption{Resolution-aware front end for one scan of one radar}
\label{alg:frontend}
\begin{algorithmic}[1]
\REQUIRE scan $\mathcal P=\{(\bm p_i,r_i,\theta_i,v_i)\}_{i=1}^{N}$ and evidence memory $\mathcal H_{t-1},\dots,\mathcal H_{t-L}$
\ENSURE clusters $\mathcal C$ and updated memory
\FOR{$i=1$ \TO $N$}
  \STATE $\ell_t\leftarrow r_i\,a(\theta_i)$ \hfill\COMMENT{cell footprint}
  \STATE $\epsilon_i\leftarrow\clip\bigl(\sqrt{\Delta_r^2+\ell_t^2+w_0^2}+\kappa\,d^{(3)}_i,\epsilon_{\min},\epsilon_{\max}\bigr)$
  \STATE $m_i\leftarrow\mathbf 1[\,|v_i|\ge v_0\,]$ \hfill\COMMENT{Doppler state}
\ENDFOR
\STATE $\mathcal V\leftarrow\{1,\ldots,N\}$
\STATE $\mathcal E\leftarrow$ undirected edges on $\mathcal V$ satisfying \eqref{eq:edges}
\STATE $\mathcal C\leftarrow$ components of $(\mathcal V,\mathcal E)$ with $\ge2$ returns
\FOR{each isolated return $i$ with $m_i=1$}
  \IF{return $i$ satisfies \eqref{eq:recovery}}
    \STATE $\mathcal C\leftarrow\mathcal C\cup\{\{i\}\}$ \hfill\COMMENT{temporal evidence \eqref{eq:recovery}}
  \ENDIF
\ENDFOR
\STATE $\mathcal H_t\leftarrow\{\bm p_i:m_i=1\}$
\STATE discard $\mathcal H_{t-L}$
\RETURN $\mathcal C$
\end{algorithmic}
\end{algorithm}

\begin{algorithm}[ht]
\caption{Common-clock grouping and information fusion at tick $t_k$}
\label{alg:fusion}
\begin{algorithmic}[1]
\REQUIRE buffer $\mathcal B_k=\{(\bm z_j,\bm R_j,s_j,t_j)\}$ with $t_j\in[t_k-T_c,t_k)$
\ENSURE fused measurements $\mathcal Z_k$
\STATE $\tilde{\bm R}_j\leftarrow\bm R_j+q(t_k-t_j)\bm I$ for all $j\in\mathcal B_k$
\STATE $\mathcal U\leftarrow\mathcal B_k$ sorted by decreasing score \eqref{eq:quality-score}
\STATE $\mathcal Z_k\leftarrow\emptyset$
\WHILE{$\mathcal U\neq\emptyset$}
  \STATE pop the first element $a$ of $\mathcal U$
  \STATE $\mathcal G\leftarrow\{a\}$
  \FOR{$b\in\mathcal U$ in order}
    \IF{$s_b\notin\{s_j\}_{j\in\mathcal G}$ \AND $(b,j)$ satisfies \eqref{eq:xgate} $\forall j\in\mathcal G$}
      \STATE $\mathcal G\leftarrow\mathcal G\cup\{b\}$
      \STATE remove $b$ from $\mathcal U$
    \ENDIF
  \ENDFOR
  \STATE $\bm R_{\mathcal G}\leftarrow\bigl(\sum_{j\in\mathcal G}\tilde{\bm R}_j^{-1}\bigr)^{-1}$
  \hfill\COMMENT{\eqref{eq:fused-covariance}}
  \STATE $\bm z_{\mathcal G}\leftarrow\bm R_{\mathcal G}\sum_{j\in\mathcal G}\tilde{\bm R}_j^{-1}\bm z_j$
  \hfill\COMMENT{\eqref{eq:fused-centroid}}
  \STATE $\mathcal Z_k\leftarrow\mathcal Z_k\cup\{(\bm z_{\mathcal G},\bm R_{\mathcal G})\}$
\ENDWHILE
\RETURN $\mathcal Z_k$ \hfill\COMMENT{one tracker update per tick}
\end{algorithmic}
\end{algorithm}

\section{Experimental Results}
\label{sec:results}

RadarScenes \cite{schumann2021radarscenes} provides 158 sequences recorded by four 77~GHz near-range radars (range up to 100~m, field of view $\pm60^\circ$) with point-wise instance labels of moving road users. We use the official split of 130 training and 28 validation sequences and report the main RadarScenes comparisons on all validation sequences: \NvalScans\ scans with \NvalReturns\ returns and \NvalObjects\ annotated object observations. The training sequences form three disjoint subsets. Of these, 100 are used to fit the birth classifier and tune the baselines, 15 to calibrate its probabilities, and 15 to select the recovery rule in Section~\ref{sec:recovery} and the singleton-pooling settings.

The sensor constants in \eqref{eq:atheta} and \eqref{eq:eps} follow the sensor description \cite{radarscenes2021sensors}: $\Delta_r=0.15$~m, $\Delta_\theta^{\mathrm c}=0.5^\circ$, $\Delta_\theta^{\mathrm e}=2^\circ$, and $\theta_{\max}=60^\circ$. The remaining constants are $w_0=0.81$~m, $\kappa=0.5$, $[\epsilon_{\min},\epsilon_{\max}]=[0.3,4]$~m, $v_0=0.3$~m/s, $\rho=\RhoFinal$~m, and $L=\LFinal$. The initial settings for $w_0$, $\kappa$, and $v_0$ came from development with access beyond the training split.

We compare with DBSCAN \cite{ester1996dbscan}, OPTICS \cite{ankerst1999optics}, HDBSCAN \cite{campello2013hdbscan}, and three radar-specific variants: range-banded DBSCAN with one radius per range band, velocity-aided DBSCAN in $(x,y,w\,v)$, and grid-based DBSCAN in the polar measurement frame \cite{kellner2012grid}. The grid search evaluates \NtuneConfigs\ configurations using every tenth scan in 40 of the 100 fitting sequences. For each baseline, we select the configuration with the highest object recovery. The selected configurations were \PrintTunedSettings.

To isolate the radius field, we equip the tuned DBSCAN with the Doppler-consistent adjacency \eqref{eq:cij} and the recovery rule \eqref{eq:recovery}. This DBSCAN$^{+}$ retains the fixed spatial radius.

Let $D$ be the returns of annotated moving objects in a scan, $T_o$ the return set of object $o$, and $C$ a predicted cluster, including any background returns. Within a scan, objects and clusters are matched one-to-one to maximize the sum of their intersection over union (IoU) scores \cite{kuhn1955hungarian}, where $\mathrm{IoU}(T_o,C)=|T_o\cap C|/|T_o\cup C|$. For each scored object observation $o$, let $I_o$ be its matched IoU or zero if it is unmatched. With $N_o$ annotated object observations in the evaluation unit, the recovery rate is
\begin{equation}
\mathrm{Rec}=\frac{1}{N_o}\sum_o\mathbf 1[I_o\ge0.75].
\label{eq:rec}
\end{equation} The point-level counterpart is the B$^3$ F-score \cite{amigo2009bcubed} over $D$, with every rejected return scored as its own singleton. Let $\mathcal C_+$ contain clusters with at least one return in $D$. For nonempty $\mathcal C_+$, the fraction of background returns is
\begin{equation}
\mathrm{Cont} = \frac{\sum_{C\in\mathcal C_+}|C\setminus D|}
                      {\sum_{C\in\mathcal C_+}|C|}.
\label{eq:cont}
\end{equation}
The merge rate counts the fraction of $\mathcal C_+$ in which the second-largest object contribution is at least two returns. False moving clusters per scan (FC) counts clusters in the moving Doppler state with no return in $D$.

Tracking uses GOSPA \cite{rahmathullah2017gospa} with cutoff $c=5$~m, order $p=2$, and $\alpha=2$. For an evaluation frame, let $X$ contain the object centroids $\bm x_i$ and $Y$ the confirmed track positions $\bm y_j$. The squared GOSPA score is
\begin{equation}
\begin{aligned}
g(X,Y)^2=\min_{\gamma\in\Gamma}\Bigl[
  &\sum_{(i,j)\in\gamma}\lVert\bm x_i-\bm y_j\rVert_2^2\\
  &+\frac{c^2}{2}\bigl(|X|+|Y|-2|\gamma|\bigr)
\Bigr],
\end{aligned}
\label{eq:gospa}
\end{equation}
where $\Gamma$ is the family of one-to-one partial assignments. Pairs beyond $c$ can be omitted because leaving both positions unmatched costs $c^2$. The first term is the localization cost, and each unmatched object or track contributes $c^2/2$ to the missed-object or false-track cost. GOSPA is averaged after taking the per-frame square root, whereas the components are averaged as squared costs. By concavity, the mean score is at most the square root of the sum of the mean components when both use the same frame weights.

Recall, identity switches (IDSW), and track fragmentations use a separate 3~m matching gate. Ratios are averaged over sequences with equal weights, and counts are summed. Paired differences are proposed minus comparison. Unadjusted 95\% percentile intervals use \Nboot\ bootstrap resamples of whole sequences.

\subsection{Front-End Evaluation}
\label{sec:frontend}

\begin{table*}[!t]
\centering
\caption{Front-end performance on 28 RadarScenes validation sequences (equal-sequence means). Rec and Rec$_1$ denote overall and single-return recovery at IoU $\ge0.75$. Cont is background contamination, and FC counts false moving clusters per scan. $\Delta$Rec is the paired recovery difference (proposed minus comparison, pp, 95\% intervals).}
\label{tab:clustering}
\footnotesize
\setlength{\tabcolsep}{5pt}
\begin{tabular}{lccccccc}
\toprule
Method & Rec $\uparrow$ & B$^3$-F1 $\uparrow$ & Cont $\downarrow$ & Merge $\downarrow$ & FC $\downarrow$ & Rec$_1$ $\uparrow$ & $\Delta$Rec (pp)\\
\midrule
\ClusteringTableRows
\bottomrule
\end{tabular}
\end{table*}

The proposed front end recovers \RecProp\ of object observations, exceeding tuned DBSCAN in \WinsOverDB\ of the \NvalSeq\ validation sequences (Table~\ref{tab:clustering}). All six tuned baselines fall below the single-return ceiling $1-\pi_1=\CeilingVal$. The proposed front end lowers contamination and merging relative to tuned DBSCAN, whose object-only B$^3$-F1 remains higher. OPTICS and HDBSCAN have lower merge rates and recover substantially fewer objects. Object recovery measures the availability of cluster measurements, while contamination can affect their centroids through \eqref{eq:centroid-shift}.

\begin{figure*}[!t]
\centering
\includegraphics[width=\textwidth]{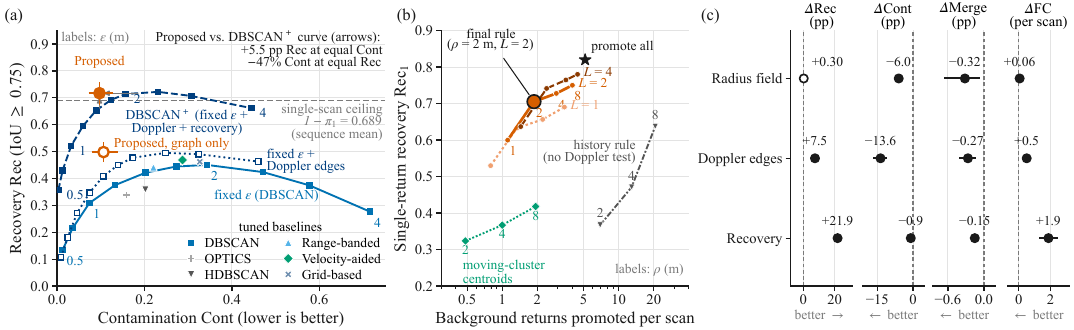}
\caption{Front-end trade-offs on the validation split. (a)~Fixed-radius recovery--contamination sweeps, with tuned baselines (dots) and the singleton ceiling (dashed). (b)~Singleton recovery versus clutter promotions across temporal rules and settings. (c)~Paired effect of each mechanism with the other two fixed (95\% intervals).}
\label{fig:planes}
\end{figure*}

At its tuned radius, DBSCAN$^{+}$ attains similar recovery with greater contamination and merging (Table~\ref{tab:clustering}). The validation sweep in Fig.~\ref{fig:planes}(a) compares the same Doppler and temporal rules across fixed radii. At the proposed contamination level, the fixed-radius variant recovers \FrontRecGain~percentage points (pp) fewer objects (\FrontRecGainCI). At matched recovery, the radius field reduces contamination by \FrontContDrop\ (\FrontContDropCI) and merges by \FrontMergeDrop.

\begin{figure*}[!t]
\centering
\includegraphics[width=\textwidth]{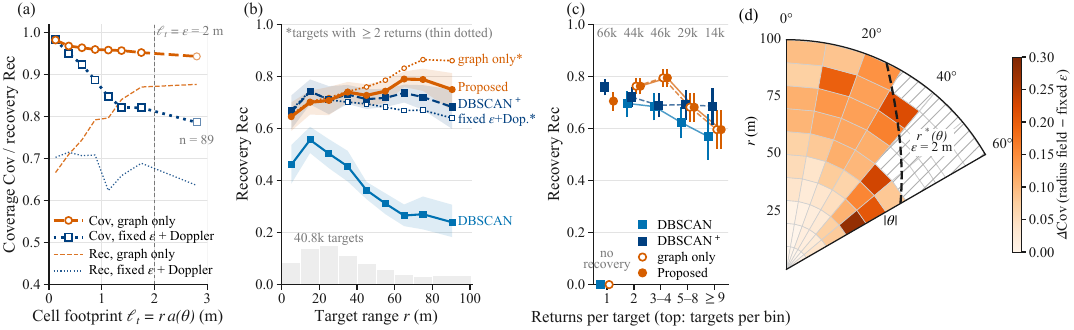}
\caption{Stratified validation results. (a)~Multi-return coverage versus cell footprint. (b)~Recovery versus range for all objects and for multi-return objects. (c)~Recovery versus return count. (d)~Coverage difference relative to the tuned fixed radius with Doppler-consistent adjacency, with the fragmentation range $r^\star(\theta)$ shown.}
\label{fig:strata}
\end{figure*}

\emph{Radius field (L1).} Fig.~\ref{fig:strata}(a) plots the coverage of multi-return objects (the fraction that receives any cluster) against $\ell_t=r\,a(\theta)$. With the tuned fixed radius, coverage decays from \CovFootLoFixedSoft\ for $\ell_t<0.25$~m to \CovFootHiFixedSoft\ for $\ell_t\in[1.5,2]$~m, as expected from the fixed-radius fragmentation limit. With the radius field, coverage is \CovFootLoGraph\ and \CovFootHiGraph\ in those bins, respectively. Recovery shows a similar pattern (Fig.~\ref{fig:strata}(b)). With the same Doppler rule, the radius field recovers \RecMultiFarGraph\ of multi-return objects beyond 60~m versus \RecMultiFarFixedSoft\ for the fixed radius, providing more opportunities for early track initiation. At 10--20~m, the fixed radius leads (\RecMultiTenTwentyFixedSoft\ versus \RecMultiTenTwentyGraph). Across all objects, DBSCAN recovery peaks at \RecAllMaxDB\ and falls to \RecAllFarDB\ at 80--100~m. Recovery with the proposed front end ranges from \RecAllMinProp\ to \RecAllMaxProp\ across the range bins.

\emph{Doppler-consistent adjacency (L2).} Without a Doppler condition, the radius field yields a contamination of \ContNoDoppler. Doppler-consistent adjacency in \eqref{eq:cij} lowers it to \ContSoft\ and raises the recovery of objects whose returns are all moving from \RecAllMovingNone\ to \RecAllMovingSoft. For the \FracStraddle\ of multi-return observations that straddle $v_0$, the velocity tolerance recovers some links removed by hard partitioning: \RecStraddleNone\ of them are recovered without a Doppler condition, \RecStraddleHard\ under a hard partition by state, and \RecStraddleSoft\ under \eqref{eq:cij}. The tolerance regains a third of what the hard partition loses, \EffSoftVsHardRec~pp of overall recovery (\EffSoftVsHardRecCI).

\emph{Temporal evidence (L3).} On the validation split, $\pi_1=\PiOneVal$ of the object observations consist of one return when averaged equally over sequences. Fig.~\ref{fig:recovery}(d) instead pools all observations. Temporal recovery retrieves \RecOneProp\ of single-return observations and lifts overall recovery by \EffRecovRec~pp (\EffRecovRecCI) from the graph-only setting to above \eqref{eq:ceiling}. It promotes \RuleBgFinal\ clutter returns per scan. The increase in false moving clusters in Table~\ref{tab:clustering} measures the resulting candidate load before tracking.

Among the alternatives in Fig.~\ref{fig:planes}(b), the centroid-history rule without a Doppler test ($\rho=4$~m) recovers \RuleRecOneHistory\ of single-return observations and promotes \RuleBgHistory\ clutter returns per scan. Promoting every isolated moving return retrieves \RuleRecOnePromote\ at \RuleBgPromote\ promoted clutter returns per scan and raises overall recovery to \RuleRecPromote. It produces \RuleFCPromote\ false moving clusters per scan, compared with \RuleFCFinal\ for Doppler-consistent temporal recovery. On the 15 selection sequences, singleton pooling is enabled for the recovery configurations and disabled for graph-only tracking. The setting $(\rho,L)=(\RhoFinal~\mathrm m,\LFinal)$ yields the lowest GOSPA of \SelGospaFinal~m. Promoting every isolated moving return, disabling recovery, and using the centroid-history rule yield \SelGospaPromote, \SelGospaGraph, and \SelGospaHistory~m, respectively.

The paired ablation in Fig.~\ref{fig:planes}(c) varies one mechanism at a time while holding the other two fixed. Relative to the tuned radius, the radius field changes recovery by \EffGeomRec~pp (\EffGeomRecCI) but contamination by \EffGeomCont\ (\EffGeomContCI) and the merge rate by \EffGeomMerge. Without the sparsity term of \eqref{eq:eps}, the recovery of the single-scan graph falls from \RecGraph\ to \RecNoSparsity, and without the cell term to \RecNoCell. A union rule, $d_{ij}\le\max(\epsilon_i,\epsilon_j)$, recovers \RecUnion\ but raises contamination to \ContUnion\ and the merge rate to \MergeUnion.

Recovery is insensitive to $\epsilon_{\max}\in[3,6]$~m and $v_0\in[0.15,1]$~m/s (\SensEpsMaxLo--\SensEpsMaxHi\ and \SensVzeroLo--\SensVzeroHi), whereas $w_0\in[0.5,1.2]$~m and $\kappa\in[0.25,1]$ trade recovery (\SensWzeroLo--\SensWzeroHi\ and \SensKappaLo--\SensKappaHi) against contamination (\SensWzeroContLo--\SensWzeroContHi\ and \SensKappaContLo--\SensKappaContHi).

\subsection{Downstream Tracking With a Common Tracker}
\label{sec:tracking}
\begin{table}[!t]
\centering
\caption{Single-radar tracking on the validation split with one tracker and one birth-classifier recipe per front end (\NtrackStreams\ streams, $\beta=0.5$). Loc., Miss, and False are mean squared GOSPA components (m$^2$). Paired intervals resample the 28 sequences.}
\label{tab:tracking}
\footnotesize
\setlength{\tabcolsep}{3pt}
\begin{tabular}{lccccccc}
\toprule
Front end & GOSPA & Recall & Loc. & Miss & False & IDSW & Frag.\\
 & (m) $\downarrow$ & (\%) $\uparrow$ & $\downarrow$ & $\downarrow$ & $\downarrow$ & $\downarrow$ & $\downarrow$\\
\midrule
\TrackingTableRows
\bottomrule
\end{tabular}
\end{table}
\begin{figure*}[!t]
\centering
\includegraphics[width=\textwidth]{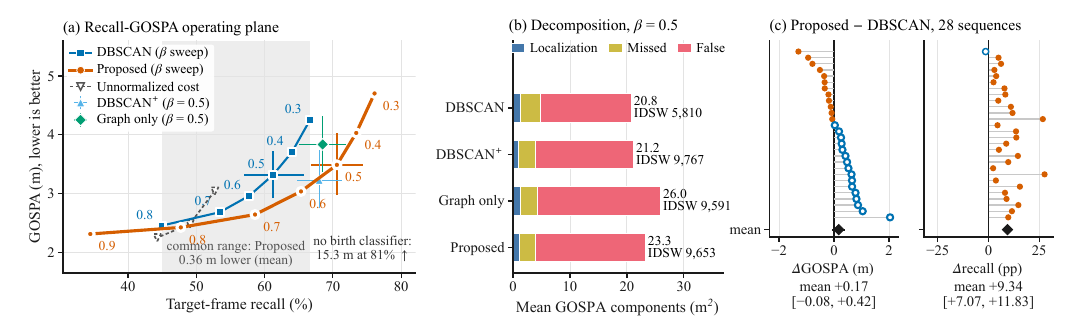}
\caption{Single-radar tracking with a common tracker. (a)~Recall--GOSPA curves over $\beta$. (b)~GOSPA components at $\beta=0.5$. (c)~Paired differences by sequence, proposed front end minus tuned DBSCAN.}
\label{fig:tracking}
\end{figure*}

We use the same tracker design (Section~\ref{sec:tracker}) for all front ends and refit the birth classifier for each using the same training procedure and data split. The selected settings enable singleton pooling for DBSCAN$^{+}$ and the proposed front end, and disable it for tuned DBSCAN and the graph-only variant.

At $\beta=0.5$, the proposed front end gains \DRecallDBSCAN~pp of recall (\DRecallDBSCANCI) over tuned DBSCAN. Table~\ref{tab:tracking} shows lower localization and missed-object costs and a higher false-track cost. The paired GOSPA change is \DGospaDBSCAN~m (\DGospaDBSCANCI), with the interval spanning zero. We interpolate the $\beta$ sweeps in Fig.~\ref{fig:tracking}(a) to compare the systems at matched recall with their selected pooling settings. Over the shared range of \CurveRecallLo--\CurveRecallHi, the proposed front end lowers GOSPA by \CurveGapMean~m on average (\CurveGapMin--\CurveGapMax~m across the range). At the nominal DBSCAN recall, the proposed front end attains \GospaPropAtDBRecall~m versus \GospaDBSCAN~m for DBSCAN. It also extends the maximum observed recall from \CurveRecallMaxDB\ to \CurveRecallMaxProp.

At the nominal threshold, the proposed front end with temporal recovery and singleton pooling lowers GOSPA by \AbsDGospaGraph~m (paired interval \DGospaGraphCI~m) and raises recall by \DRecallGraph~pp (\DRecallGraphCI) relative to the graph-only configuration without pooling. This is a system-level comparison at the selected tracker settings. DBSCAN$^{+}$ has \AbsDRecallDBSCANplus~pp less recall (proposed minus DBSCAN$^{+}$: \DRecallDBSCANplusCI~pp) and a GOSPA lower by \AbsDGospaDBSCANplus~m (paired change \DGospaDBSCANplusCI~m). The fixed-threshold comparison therefore reflects a recall--false-track trade-off. With Doppler-consistent front ends, the single-radar identity-switch rate is higher. For the proposed front end and DBSCAN, the rates are \IdswRateProposed\ and \IdswRateDBSCAN\ per 1000 matched observations, respectively. The grouped multi-radar results in Section~\ref{sec:fusionres} show how the rates compare under a common-clock tracker.

Birth filtering and normalized association affect the operating range. With the learned birth filter disabled, the false-track cost rises to \FalseRuleBirth~m$^2$ and GOSPA to \GospaRuleBirth~m. With unnormalized association costs, recall saturates at \RawRecallMax\ even at $\beta=0.1$, consistent with the additional cutoff $d_{kj}^2\le c_{\mathrm m}$ for unnormalized costs. At shared recall, the GOSPA difference between unnormalized and normalized costs ranges from \RawGapMin\ to \RawGapMax~m.

\subsection{Multi-Radar Fusion}
\label{sec:fusionres}
\newcommand{\FusUnmCountCen}{77,477}
\newcommand{\FusUnmCountFus}{46,692}

\begin{table}[!t]
\centering
\caption{Common-clock tracking with four radars on the validation split (\FusTicks\ ticks of 50~ms). Unm. is the equal-sequence mean share of confirmed track outputs without a matching object.}
\label{tab:fusion}
\footnotesize
\setlength{\tabcolsep}{2.5pt}
\begin{tabular}{lcccccccc}
\toprule
Configuration & GOSPA & Recall & Loc. & Miss & False & IDSW & Frag. & Unm.\\
 & (m) $\downarrow$ & (\%) $\uparrow$ & $\downarrow$ & $\downarrow$ & $\downarrow$ & $\downarrow$ & $\downarrow$ & (\%) $\downarrow$\\
\midrule
\FusionTableRows
\bottomrule
\end{tabular}
\end{table}

\begin{figure}[!t]
\centering
\includegraphics[width=\columnwidth]{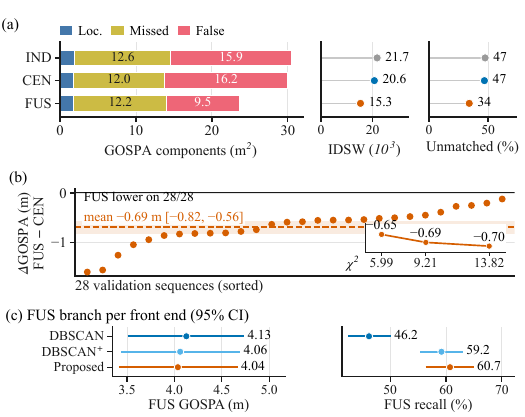}
\caption{Common-clock fusion results. (a)~GOSPA components, identity switches, and unmatched outputs. (b)~Paired GOSPA changes from central tracking to grouped fusion, with gate sensitivity in the inset. (c)~Grouped fusion by front end (95\% intervals).}
\label{fig:fusionres}
\end{figure}

The three configurations in Table~\ref{tab:fusion} use the same accepted measurements, IMM design, and 50~ms clock. Independent tracking runs one tracker per radar and pools the outputs. Central tracking feeds all ungrouped measurements to one tracker, while grouped fusion feeds the output of Algorithm~\ref{alg:fusion} to one tracker. Central tracking improves recall over independent tracking. Relative to ungrouped central tracking, adding grouping and information fusion changes GOSPA by \FusDGospa~m (\FusDGospaCI), with a reduction in every validation sequence (Fig.~\ref{fig:fusionres}(b)).

The main change is a reduction in the false-track cost of \FusDFalse~m$^2$ (paired interval \FusDFalseCI). Identity switches fall by \FusIdswDrop. The total number of unmatched track outputs across sequences drops from \FusUnmCountCen\ to \FusUnmCountFus\ (\FusUnmDrop). The equal-sequence mean share of unmatched outputs falls from \FusUnmCen\ to \FusUnmFus. These gains accompany a recall decrease of less than 1~pp at the point estimate (\FusDRecall~pp, \FusDRecallCI) and \FusDFragSeq\ additional fragmentations per sequence (\FusDFragSeqCI). The localization cost changes by \FusDLoc~m$^2$, with an interval spanning zero (\FusDLocCI). Over \FusMultiGroups\ multi-radar groups, the mean $\sqrt{\det\bm R_{\mathcal G}}$ is \FusDetRatio\ times the mean of the smallest age-adjusted single-radar value in each group. This ratio describes reported uncertainty under \eqref{eq:fused-covariance}, whereas the localization cost measures observed position errors. Gates of 5.99, 9.21, and 13.82 in \eqref{eq:xgate} give GOSPA values of \FusGospaGateLo, \FusGospaFus, and \FusGospaGateHi~m, respectively.

With grouped fusion, tuned DBSCAN yields \FusGospaFusDB~m at \FusRecallFusDB\ recall, and the proposed front end yields \FusGospaFus~m at \FusRecallFus. The paired difference is \FusDRecallVsDB~pp in recall (\FusDRecallVsDBCI) and \FusDGospaVsDB~m in GOSPA (\FusDGospaVsDBCI). The normalized identity-switch rates become similar: \FusIdswRateFUSProp\ with the proposed front end and \FusIdswRateFUSDB\ with tuned DBSCAN per 1000 matched observations (Fig.~\ref{fig:fusionres}(c)).

\subsection{Cross-Sensor Portability and Limitations}
\label{sec:portability}

MAN TruckScenes \cite{fent2024truckscenes} uses six Continental ARS~548 4-D radars mounted on a truck. We transfer the front end by updating only the sensor-dependent scales $\Delta_r=\TsSigmaR$~m, $\Delta_\theta^{\mathrm c}=\TsThetaC^\circ$, and $\Delta_\theta^{\mathrm e}=\TsThetaE^\circ$ at $\theta_{\max}=\TsThetaMax^\circ$ \cite{continental2021ars548}. The 3-dB azimuth beamwidths serve as proxies for angular resolution, with $\theta_{\max}$ denoting the off-axis beamwidth reference. The RDI output field of view is $\pm50^\circ$. We align each annotated 3-D box to the radar timestamp and expand it by 0.25~m on each side. A return is assigned to an object if it lies in exactly one such box. We use motion attributes when available and a box-speed threshold of 0.5~m/s for the remaining nonstatic classes. The two criteria agree for \TsAttrAgree\ of annotations with both labels. The comparison uses the \TsScenes\ of \TsScenesTotal\ validation scenes for which all compared configurations completed within the computation budget (\TsObjects\ moving-object observations, $\pi_1=\TsPiOne$). Four radar sweeps preceding each key frame initialize the evidence buffer. Only the key frame is scored. We include fixed radii selected on the evaluated scenes as well as the radius carried over from RadarScenes.

The transferred front end recovers \TsRecProp\ (\TsRecPropCI), compared with \TsRecDB\ for DBSCAN at its best radius of \TsEpsDB~m. The paired gain is \TsDeltaDB~pp (\TsDeltaDBCI) and is positive in \TsBetterDB\ of the \TsScenes\ scenes. Without temporal recovery, the proposed graph improves on that DBSCAN setting by \TsDeltaGraphDB~pp (\TsDeltaGraphDBCI). DBSCAN$^{+}$, which also uses Doppler-consistent links and temporal recovery, attains \TsRecDBplus\ at the best fixed radius of \TsEpsDBplus~m (proposed minus DBSCAN$^{+}$: \TsDeltaDBplus~pp, \TsDeltaDBplusCI). It attains \TsRecDBplusTwo\ at the 2~m radius carried over from RadarScenes, with \TsContDBplusTwo\ contamination compared with \TsContProp\ for the radius field. The comparison motivates recalibrating the scatterer-spread and sparsity parameters $w_0$ and $\kappa$ for new platforms. The box-derived labels also affect contamination: only \TsStaticWithin\ of returns outside all boxes have $|v_i|<v_0$.

Near-tangential motion can produce radial speeds below $v_0$ for moving objects. Multi-frame kinematics could complement the instantaneous Doppler state in this regime. The downstream birth classifier requires labeled training data, and the fusion covariance assumes uncorrelated errors around a common position. Label-free initiation and covariance calibration for shared errors and differing sensor views remain open problems.

\section{Conclusion}
\label{sec:conclusion}
The RadarScenes results show that resolution-aware neighborhoods, Doppler-consistent edges, and temporal evidence help recover sparse automotive radar observations. Temporal recovery retrieves singletons at the cost of additional false moving candidates. With the selected single-radar tracker settings, the proposed front end achieves lower GOSPA than tuned DBSCAN at matched recall. In multi-radar tracking, grouping and fusing asynchronous cluster measurements reduces false-track cost and identity switches relative to ungrouped central tracking, with a small decrease in recall. On MAN TruckScenes, updating only the sensor-dependent scales yields higher recovery than DBSCAN at its best tested radius. The fixed-radius variant with the same Doppler and recovery rules achieves higher recovery than the proposed front end. These findings motivate calibration of the radius field across sensors and validation of the fused covariance under correlated measurement errors.

\bibliographystyle{IEEEtran}
\bibliography{refs}

@inproceedings{schumann2021radarscenes,
  author    = {Ole Schumann and Markus Hahn and Nicolas Scheiner and Fabio Weishaupt and Julius F. Tilly and J{\"u}rgen Dickmann and Christian W{\"o}hler},
  title     = {{RadarScenes}: A real-world radar point cloud data set for automotive applications},
  booktitle = {Proc. IEEE 24th Int. Conf. Inf. Fusion (FUSION)},
  address   = {Sun City, South Africa},
  month     = nov,
  year      = {2021},
  pages     = {1--8},
  doi       = {10.23919/FUSION49465.2021.9627037}
}

@inproceedings{ester1996dbscan,
  author    = {Martin Ester and Hans-Peter Kriegel and J{\"o}rg Sander and Xiaowei Xu},
  title     = {A density-based algorithm for discovering clusters in large spatial databases with noise},
  booktitle = {Proc. 2nd Int. Conf. Knowl. Discovery Data Mining (KDD)},
  publisher = {AAAI Press},
  address   = {Portland, OR, USA},
  month     = aug,
  year      = {1996},
  pages     = {226--231}
}

@inproceedings{ankerst1999optics,
  author    = {Mihael Ankerst and Markus M. Breunig and Hans-Peter Kriegel and J{\"o}rg Sander},
  title     = {{OPTICS}: Ordering points to identify the clustering structure},
  booktitle = {Proc. ACM SIGMOD Int. Conf. Manage. Data},
  address   = {Philadelphia, PA, USA},
  month     = jun,
  year      = {1999},
  pages     = {49--60},
  doi       = {10.1145/304182.304187}
}

@inproceedings{campello2013hdbscan,
  author    = {Ricardo J. G. B. Campello and Davoud Moulavi and Joerg Sander},
  title     = {Density-based clustering based on hierarchical density estimates},
  booktitle = {Proc. 17th Pacific-Asia Conf. Knowl. Discovery Data Mining (PAKDD)},
  series    = {Lecture Notes in Computer Science},
  volume    = {7819},
  publisher = {Springer},
  address   = {Gold Coast, QLD, Australia},
  month     = apr,
  year      = {2013},
  pages     = {160--172},
  doi       = {10.1007/978-3-642-37456-2_14}
}

@article{liu2023instance,
  author  = {Jianan Liu and Weiyi Xiong and Liping Bai and Yuxuan Xia and Tao Huang and Wanli Ouyang and Bing Zhu},
  title   = {Deep instance segmentation with automotive radar detection points},
  journal = {IEEE Trans. Intell. Veh.},
  volume  = {8},
  number  = {1},
  pages   = {84--94},
  month   = jan,
  year    = {2023},
  doi     = {10.1109/TIV.2022.3168899}
}

@electronic{radarscenes2021sensors,
  author = {{RadarScenes}},
  title  = {Sensor setup},
  month  = mar,
  year   = {2021},
  url    = {https://radar-scenes.com/dataset/sensors/},
  note   = {{Accessed}: Dec. 1, 2026}
}

@article{blom1988imm,
  author  = {H. A. P. Blom and Yaakov Bar-Shalom},
  title   = {The interacting multiple model algorithm for systems with {M}arkovian switching coefficients},
  journal = {IEEE Trans. Autom. Control},
  volume  = {33},
  number  = {8},
  pages   = {780--783},
  month   = aug,
  year    = {1988},
  doi     = {10.1109/9.1299}
}

@inproceedings{julier1997nondivergent,
  author    = {Simon J. Julier and Jeffrey K. Uhlmann},
  title     = {A non-divergent estimation algorithm in the presence of unknown correlations},
  booktitle = {Proc. Amer. Control Conf. (ACC)},
  volume    = {4},
  address   = {Albuquerque, NM, USA},
  month     = jun,
  year      = {1997},
  pages     = {2369--2373},
  doi       = {10.1109/ACC.1997.609105}
}

@article{amigo2009bcubed,
  author  = {Enrique Amig{\'o} and Julio Gonzalo and Javier Artiles and Felisa Verdejo},
  title   = {A comparison of extrinsic clustering evaluation metrics based on formal constraints},
  journal = {Inf. Retr.},
  volume  = {12},
  number  = {4},
  pages   = {461--486},
  month   = aug,
  year    = {2009},
  doi     = {10.1007/s10791-008-9066-8}
}

@inproceedings{rahmathullah2017gospa,
  author    = {Abu Sajana Rahmathullah and {\'A}ngel F. Garc{\'i}a-Fern{\'a}ndez and Lennart Svensson},
  title     = {Generalized optimal sub-pattern assignment metric},
  booktitle = {Proc. IEEE 20th Int. Conf. Inf. Fusion (FUSION)},
  address   = {Xi'an, China},
  month     = jul,
  year      = {2017},
  pages     = {1--8},
  doi       = {10.23919/ICIF.2017.8009645}
}

@article{patole2017automotive,
  author  = {Sujeet Milind Patole and Murat Torlak and Dan Wang and Murtaza Ali},
  title   = {Automotive radars: A review of signal processing techniques},
  journal = {IEEE Signal Process. Mag.},
  volume  = {34},
  number  = {2},
  pages   = {22--35},
  month   = mar,
  year    = {2017},
  doi     = {10.1109/MSP.2016.2628914}
}

@inproceedings{kellner2012grid,
  author    = {Dominik Kellner and Jens Klappstein and Klaus Dietmayer},
  title     = {Grid-based {DBSCAN} for clustering extended objects in radar data},
  booktitle = {Proc. IEEE Intell. Veh. Symp. (IV)},
  address   = {Alcal{\'a} de Henares, Spain},
  month     = jun,
  year      = {2012},
  pages     = {365--370},
  doi       = {10.1109/IVS.2012.6232167}
}

@inproceedings{scheiner2019multistage,
  author    = {Nicolas Scheiner and Nils Appenrodt and J{\"u}rgen Dickmann and Bernhard Sick},
  title     = {A multi-stage clustering framework for automotive radar data},
  booktitle = {Proc. IEEE Intell. Transp. Syst. Conf. (ITSC)},
  address   = {Auckland, New Zealand},
  month     = oct,
  year      = {2019},
  pages     = {2060--2067},
  doi       = {10.1109/ITSC.2019.8916873}
}

@inproceedings{schlichenmaier2016adaptive,
  author    = {Johannes Schlichenmaier and Fabian Roos and Martin Kunert and Christian Waldschmidt},
  title     = {Adaptive clustering for contour estimation of vehicles for high-resolution radar},
  booktitle = {Proc. IEEE MTT-S Int. Conf. Microw. Intell. Mobility (ICMIM)},
  address   = {San Diego, CA, USA},
  month     = may,
  year      = {2016},
  pages     = {1--4},
  doi       = {10.1109/ICMIM.2016.7533930}
}

@inproceedings{schlichenmaier2019velocity,
  author    = {Johannes Schlichenmaier and Fabian Roos and Philipp H{\"u}gler and Christian Waldschmidt},
  title     = {Clustering of closely adjacent extended objects in radar images using velocity profile analysis},
  booktitle = {Proc. IEEE MTT-S Int. Conf. Microw. Intell. Mobility (ICMIM)},
  address   = {Detroit, MI, USA},
  month     = apr,
  year      = {2019},
  pages     = {1--4},
  doi       = {10.1109/ICMIM.2019.8726765}
}

@inproceedings{wagner2015modification,
  author    = {Thomas Wagner and Reinhard Feger and Andreas Stelzer},
  title     = {Modification of {DBSCAN} and application to range/{D}oppler/{DoA} measurements for pedestrian recognition with an automotive radar system},
  booktitle = {Proc. Eur. Radar Conf. (EuRAD)},
  address   = {Paris, France},
  month     = sep,
  year      = {2015},
  pages     = {269--272},
  doi       = {10.1109/EuRAD.2015.7346289}
}

@article{scheiner2021object,
  author  = {Nicolas Scheiner and Florian Kraus and Nils Appenrodt and J{\"u}rgen Dickmann and Bernhard Sick},
  title   = {Object detection for automotive radar point clouds---{A} comparison},
  journal = {AI Perspect.},
  volume  = {3},
  number  = {1},
  month   = nov,
  year    = {2021},
  note    = {{Art.} no. 6},
  doi     = {10.1186/s42467-021-00012-z}
}

@article{granstrom2017extended,
  author  = {Karl Granstr{\"o}m and Marcus Baum and Stephan Reuter},
  title   = {Extended object tracking: Introduction, overview, and applications},
  journal = {J. Adv. Inf. Fusion},
  volume  = {12},
  number  = {2},
  pages   = {139--174},
  month   = dec,
  year    = {2017}
}

@article{kuhn1955hungarian,
  author  = {Harold W. Kuhn},
  title   = {The {H}ungarian method for the assignment problem},
  journal = {Nav. Res. Logist. Quart.},
  volume  = {2},
  number  = {1--2},
  pages   = {83--97},
  month   = mar,
  year    = {1955},
  doi     = {10.1002/nav.3800020109}
}

@article{rao1993decentralized,
  author  = {B. S. Y. Rao and Hugh F. Durrant-Whyte and J. A. Sheen},
  title   = {A fully decentralized multi-sensor system for tracking and surveillance},
  journal = {Int. J. Robot. Res.},
  volume  = {12},
  number  = {1},
  pages   = {20--44},
  month   = feb,
  year    = {1993},
  doi     = {10.1177/027836499301200102}
}

@article{sarkar2026extended,
  author  = {Sanglap Sarkar and Anirban Roy},
  title   = {Extended object tracking algorithms within interacting multiple model framework for automotive radar applications},
  journal = {IEEE Trans. Radar Syst.},
  volume  = {4},
  pages   = {1415--1425},
  month   = jul,
  year    = {2026},
  doi     = {10.1109/TRS.2026.3718282}
}

@article{zhu2026redefining,
  author  = {Simin Zhu and Satish Ravindran and Alexander G. Yarovoy and Francesco Fioranelli},
  title   = {Redefining radar segmentation: Simultaneous static-moving segmentation and ego-motion estimation using radar point clouds},
  journal = {IEEE Trans. Radar Syst.},
  volume  = {4},
  pages   = {771--786},
  year    = {2026},
  doi     = {10.1109/TRS.2026.3678682}
}

@article{zhu2025deepegoplus,
  author  = {Simin Zhu and Satish Ravindran and Lihui Chen and Alexander G. Yarovoy and Francesco Fioranelli},
  title   = {{DeepEgo+}: Unsynchronized radar sensor fusion for robust vehicle ego-motion estimation},
  journal = {IEEE Trans. Radar Syst.},
  volume  = {3},
  pages   = {483--497},
  year    = {2025},
  doi     = {10.1109/TRS.2025.3546001}
}

@article{schlichenmaier2023network,
  author  = {Johannes Schlichenmaier and Maximilian Steiner and Timo Grebner and Christian Waldschmidt},
  title   = {Clustering and subsequent contour and motion estimation of automotive objects using a network of cooperative radar sensors},
  journal = {IEEE Trans. Veh. Technol.},
  volume  = {72},
  number  = {1},
  pages   = {428--443},
  month   = jan,
  year    = {2023},
  doi     = {10.1109/TVT.2022.3204965}
}

@inproceedings{fent2024truckscenes,
  author    = {Felix Fent and Fabian Kuttenreich and Florian Ruch and Farija Rizwin and Stefan Juergens and Lorenz Lechermann and Christian Nissler and Andrea Perl and Ulrich Voll and Min Yan and Markus Lienkamp},
  title     = {{MAN TruckScenes}: A multimodal dataset for autonomous trucking in diverse conditions},
  booktitle = {Proc. Adv. Neural Inf. Process. Syst. (NeurIPS)},
  address   = {Vancouver, BC, Canada},
  month     = dec,
  volume    = {37},
  pages     = {62062--62082},
  year      = {2024},
  doi       = {10.52202/079017-1982}
}

@inproceedings{zhang2024adaptive,
  author    = {Luyi Zhang and Jinhang Zhang and Haixin Shi and Lu Gao and Xiaopeng Hu and Rui Chen},
  title     = {Adaptive point cloud clustering algorithm for practical roadside {mmWave} radar systems},
  booktitle = {Proc. IEEE 99th Veh. Technol. Conf. (VTC2024-Spring)},
  address   = {Singapore},
  month     = jun,
  year      = {2024},
  pages     = {1--5},
  doi       = {10.1109/VTC2024-Spring62846.2024.10683343}
}

@article{malzer2021constraint,
  author  = {Claudia Malzer and Marcus Baum},
  title   = {Constraint-based hierarchical cluster selection in automotive radar data},
  journal = {Sensors},
  volume  = {21},
  number  = {10},
  note    = {{Art.} no. 3410},
  month   = may,
  year    = {2021},
  doi     = {10.3390/s21103410}
}

@article{aeberhard2012track,
  author  = {Michael Aeberhard and Stefan Schlichth{\"a}rle and Nico Kaempchen and Torsten Bertram},
  title   = {Track-to-track fusion with asynchronous sensors using information matrix fusion for surround environment perception},
  journal = {IEEE Trans. Intell. Transp. Syst.},
  volume  = {13},
  number  = {4},
  pages   = {1717--1726},
  month   = dec,
  year    = {2012},
  doi     = {10.1109/TITS.2012.2202229}
}

@article{ng2025statistical,
  author  = {Harn Tung Ng and Haidi Ibrahim and Parvathy Rajendran},
  title   = {Statistical-based methods to improve precision of {DBSCAN} clustering algorithm for obstacle detection application in autonomous vehicles},
  journal = {Multimedia Tools Appl.},
  volume  = {84},
  number  = {38},
  pages   = {47101--47125},
  month   = jul,
  year    = {2025},
  doi     = {10.1007/s11042-025-20986-w}
}

@misc{continental2021ars548,
  author       = {{Continental ADC GmbH}},
  title        = {{ARS 548 RDI} Long Range Radar Sensor 77 {GHz}: Short Description},
  howpublished = {Data sheet, version 1.0, pp. 19--20},
  month        = sep,
  year         = {2021}
}

\end{document}